\documentclass[11pt,a4paper]{article}
\usepackage[T1]{fontenc}
\usepackage[utf8]{inputenc}
\usepackage{textcomp}
\usepackage{lmodern}
\usepackage[margin=26mm]{geometry}
\usepackage{microtype}
\usepackage{graphicx}
\usepackage{flafter}
\usepackage{booktabs,tabularx,array}
\usepackage{enumitem}
\setlist{itemsep=2pt,topsep=4pt}
\usepackage[font=small,labelfont=bf]{caption}
\usepackage{cite}
\usepackage{xurl}
\usepackage{xcolor}
\definecolor{link}{HTML}{1F4E8C}
\usepackage[colorlinks,allcolors=link]{hyperref}

\title{Post-Quantum OpenID Connect: Measuring the Performance Overhead of ML-DSA Token Signatures and Hybrid TLS in Authorization Code Flows}
\author{%
  Naohiro Fujie\\[2pt]
  {\small MIRAI Design Laboratory}\\
  {\small ITOCHU Techno-Solutions Corporation}\\
  {\small OpenID Foundation Japan}\\
  {\small Tokyo, Japan}\\
  {\small\href{mailto:naohiro.fujie@ctc-g.co.jp}{\texttt{naohiro.fujie@ctc-g.co.jp}}}
  \and
  Shigeya Suzuki\\[2pt]
  {\small Global Research Institute}\\
  {\small Keio University}\\
  {\small Tokyo, Japan}\\
  {\small\href{mailto:shigeya@wide.ad.jp}{\texttt{shigeya@wide.ad.jp}}}}
\hypersetup{pdftitle={Post-Quantum OpenID Connect: Measuring the Performance Overhead of ML-DSA Token Signatures and Hybrid TLS in Authorization Code Flows},pdfauthor={Naohiro Fujie, Shigeya Suzuki}}
\date{3 January 2027}

\begin{document}
\maketitle

\begin{abstract}
The OpenID Foundation (OIDF) and its Connect Working Group began active work on post-quantum (PQ) migration in 2026, following the publication of ML-DSA for JOSE (RFC 9964) and hybrid ML-KEM key agreement for TLS 1.3 (RFC 10024). Most of the debate so far concerns interoperability and crypto agility; quantitative data on the cost of migration remains scarce. We measure that cost at three layers: JWS token signatures, TLS 1.3 handshakes, and a complete OpenID Connect Authorization Code flow with \texttt{private\_key\_jwt} client authentication. We compare seven configurations, from classical (RS256/ES256, ECDSA certificates, X25519) to full PQ (ML-DSA-65 tokens and certificates, X25519MLKEM768), on six machines spanning cloud and private VMs, a low-power x86 mini PC and Apple Silicon, all with the same pinned library versions; a seventh, an x86 laptop, adds the token measurements.

Hybrid key agreement adds about 2.3~KB and 43--267~\textmu{}s of CPU (17--31\%) per handshake. ML-DSA-44 ID Tokens are 5.9 times larger than ES256 tokens; signing is 15--23 times slower, but verification only 1.25--1.96 times slower. A full PQ configuration at ML-DSA-44 adds 1.5--9.3~ms to an end-to-end login on new connections over ES256 (+40--91\%) and 0.4--5.0~ms over RS256. When only the token signature changes, the OP carries 61--63\% of the added CPU time and an RP that signs client assertions 33--36\%. The dominant risk is size rather than computation. ML-DSA-65 and ML-DSA-87 certificate chains exceed the typical TCP initial congestion window; in our model this adds one round trip per connection (about +150~ms per login on a 60~ms mobile link). Our two-certificate ML-DSA-44 chain fits, but not with two SCTs signed with ML-DSA-44. ML-DSA-65 ID Tokens also exceed the 4,096 bytes that browsers are asked to support per cookie, and so do ML-DSA-44 tokens once they are encrypted for storage in one. We also show that platform-specific builds of the bundled OpenSSL can distort PQ benchmarks by up to an order of magnitude, and that background load and power conditions on one laptop moved the ML-DSA-to-ES256 signing ratio from 21 to 30. NIST's transition schedule of December 2026 ends new use of P-256, and so of ES256, after 2027 in the systems it covers, and recommends ML-DSA-65 as the default. We relate our findings to that schedule and to the open questions in the OIDF discussion: algorithm negotiation (OSKAN), JWK Set robustness, hybrid versus composite signatures, and cache-bounded algorithm withdrawal. We release our benchmark harness.
\end{abstract}

\section{Introduction}\label{sec:1}

OpenID Connect (OIDC) relies on public-key cryptography in two places. Token signatures (ID Tokens, JWT access tokens, client assertions, request objects) use JOSE with RS256 or ES256. The transport uses TLS with ECDHE key agreement and RSA or ECDSA certificates. A cryptographically relevant quantum computer would break both. Key agreement is the more urgent of the two, because traffic recorded today can be decrypted later. Signatures have usually been treated as less urgent, but they are harder to replace, since every relying party (RP) must be able to parse and verify the new format. In December 2026 that assumption weakened: NIST scheduled the end of new P-256 signatures for the end of 2027 in the systems its schedule covers~\cite{nisttrans} (Section~\ref{sec:2.1}).

The standards for the replacement now exist. ML-DSA~\cite{fips} is registered for JOSE and COSE as RFC 9964~\cite{rfc9964}, with the \texttt{AKP} key type. Hybrid ML-KEM groups such as X25519MLKEM768 are standardized for TLS 1.3 in RFC 10024~\cite{rfc10024}. PQ/traditional composite JOSE signatures are a JOSE working group draft~\cite{josecomposite}. Inside the OIDF, the Connect Working Group published migration guidance in September 2026~\cite{oidfblog}. Its mailing list and calls have since debated JWK Set robustness, per-client algorithm selection, and a negotiation proposal called OSKAN~\cite{wgaug,wgoct,wgdec,oskan,arora}.

That discussion is mostly qualitative. The OIDF guidance warns that larger structures such as ID Tokens may exceed hard size limits~\cite{oidfblog}, but gives no measurements. Earlier academic work adapted OAuth 2.0 and OIDC to PQ candidates before FIPS 204 was final~\cite{schardong}, estimated the CPU load of a SAML and OIDC federation hub~\cite{fabrizio}, and prototyped a hybrid flow with Falcon and Kyber~\cite{mitpq}. We are not aware of measurements that cover tokens, TLS and the full flow with the registered JOSE algorithms.

This paper contributes:

\begin{enumerate}
  \item Measurements of JWS sign and verify cost and token size for classical, ML-DSA (RFC 9964) and composite (draft-ietf-jose-pq-composite-sigs-06) algorithms.
  \item Measurements of TLS 1.3 handshake CPU time and bytes on the wire for five certificate types and four key-agreement groups, using OpenSSL 3.6.5.
  \item An end-to-end benchmark of the Authorization Code flow with separate OP, RP and resource server (RS) processes, under cold and pooled back-channel connections.
  \item A replication on seven machines (x86 and arm64, virtualized and physical; two of them run by an independent contributor) with pinned library versions, which separates portable findings from machine-dependent ones.
  \item A WAN latency model based on the measured bytes, in which ML-DSA-65 and larger certificate chains cross the TCP initial window.
  \item A mapping of these results onto the open issues in the OIDF discussion, with a list of remaining work.
\end{enumerate}

\section{Background and Standardization Status}\label{sec:2}

\subsection{Primitives and IETF specifications}\label{sec:2.1}

ML-DSA (FIPS 204) defines three parameter sets. ML-DSA-44 has a 1,312-byte public key and a 2,420-byte signature; ML-DSA-65 has 1,952 and 3,309 bytes; ML-DSA-87 has 2,592 and 4,627 bytes. RFC 9964 registers the JOSE identifiers \texttt{ML-\allowbreak{}DSA-\allowbreak{}44}, \texttt{ML-\allowbreak{}DSA-\allowbreak{}65} and \texttt{ML-\allowbreak{}DSA-\allowbreak{}87}, defines the \texttt{AKP} key type, and allows only the 32-byte seed as the private-key format~\cite{rfc9964}. The IANA registrations date from July 2025~\cite{selfissued}.

The JOSE composite draft combines ML-DSA with ECDSA or EdDSA (for example \texttt{ML-\allowbreak{}DSA-\allowbreak{}44-\allowbreak{}ES256}) and aligns its encodings with the LAMPS X.509 composite construction~\cite{josecomposite,rfc10073}. At IETF 127 its authors proposed trimming the algorithm list toward a minimal set~\cite{jose127}; draft -07 (23 November) lists five algorithms. For TLS, RFC 10024 (August 2026) defines X25519MLKEM768, SecP256r1MLKEM768 and SecP384r1MLKEM1024~\cite{rfc10024}. The specification for ML-DSA certificates in TLS 1.3 is in the RFC Editor queue~\cite{tlsmldsa}. On the TLS list in October 2024, one implementer argued that PQ certificates bring the WebPKI no security benefit until a quantum computer is near, while costing extra bytes; others favoured offering both kinds of certificate early~\cite{tlslist}.

The classical baseline is also moving. An individual draft of December 2026 would deprecate ES256, Ed25519 and the P-256 and X25519 curves for JOSE and COSE. It leaves RS256 in place and names no replacements~\cite{jonesalg}.

On 30 December 2026 NIST updated its algorithm transition schedule~\cite{nisttrans}. Elliptic curves below 384 bits, including P-256 and Ed25519, are now deprecated, and after 2027 they are disallowed for new signatures and key establishment; verifying existing signatures remains allowed. RSA with at least 2,048 bits and P-384 are deprecated after 2028, and are planned to be disallowed after 2032. A disallowed curve may still serve as one component of a hybrid KEM or a dual signature whose other component is approved. All three ML-DSA parameter sets are acceptable, and ML-DSA-65 is the recommended default. A joint statement by five US agencies on the same day names P-256 and Ed25519 among the algorithms to replace quickly~\cite{usgjoint}. Both respond to reported advances in cryptanalysis, but neither gives technical details. NIST's page does not state whom the schedule binds. It replaces the transition guidelines in SP~800-131A~\cite{sp800131a} and IR~8547~\cite{ir8547}. SP~800-131A was written for US federal agencies, and other jurisdictions set their own schedules. In Japan, for example, the CRYPTREC list of 25 December 2026 includes all three ML-DSA parameter sets and advises ML-DSA-65 or ML-DSA-87 where possible~\cite{cryptrec}.

\subsection{Discussion in the OpenID Foundation}\label{sec:2.2}

The OIDF treated PQ as a priority from 2024. A panel at its April 2024 workshop agreed that PQ threats to identity tokens, credentials and trust ecosystems need immediate attention~\cite{oidf2024}. The concrete work in 2026 happened in the Connect Working Group, on its mailing list (openid-specs-ab) and calls (Table~\ref{tab:oidf}).

\begin{table}[!htb]
\centering\small
\caption{Discussion of PQ migration in and around the OpenID Foundation, 2026 (newest first).}\label{tab:oidf}
\begin{tabularx}{\linewidth}{@{}l>{\raggedright\arraybackslash}p{0.25\linewidth}>{\raggedright\arraybackslash}X@{}}
\toprule
Date (2026) & Venue & Item \\
\midrule
24--27 Dec & openid-specs-ab and IETF lists~\cite{campbell,madden} & Campbell et al.\ propose an \texttt{Accept} header value by which clients signal that they skip unknown keys, so that OPs can serve PQ keys from the existing \texttt{jwks\_\allowbreak{}uri}. Replies raise silent downgrade and the lack of any signal to broken clients \\\addlinespace[2pt]
18 Dec & openid-specs-ab~\cite{arora} & Six JWT libraries measured: none reads Cache-Control; five drop a withdrawn key within 10 minutes. Hardt welcomes the proposed cache limit for OSKAN \\\addlinespace[2pt]
17 Dec & Connect WG call~\cite{wgdec} & Members debate hybrid versus pure PQ, whether to name composites or specific algorithms, and annual algorithm rotation. OSKAN presented. Short-term guidance prioritised; errata to follow separately \\\addlinespace[2pt]
14 Dec & openid-specs-ab~\cite{oskan} & OSKAN updated and a FAQ published in response to questions from the 10 December call \\\addlinespace[2pt]
10 Dec & openid-specs-ab~\cite{arora} & Comments on OSKAN: cache-bounded algorithm withdrawal, conformance tests, configuration-only algorithm policy \\\addlinespace[2pt]
7 Dec & openid-specs-ab~\cite{oskan} & OSKAN introduced for WG consideration \\\addlinespace[2pt]
16 Nov & IETF individual draft~\cite{demedeiros} & de Medeiros proposes signing-algorithm discovery and a per-request \texttt{jwt\_\allowbreak{}signing\_\allowbreak{}algorithm} parameter \\\addlinespace[2pt]
2 Nov & OpenID Workshop (as reported in~\cite{selfissued}) & ``Post-Quantum Cryptography'' session (Jones, Heenan) \\\addlinespace[2pt]
1 Oct & Connect WG call (agenda)~\cite{wgoct} & Proposed spec changes tracked in a shared document; public Slack channel for PQC readiness; issue \#2153 \\\addlinespace[2pt]
17 Sep & OIDF blog~\cite{oidfblog} & ``Post-Quantum OpenID Connect'' migration guidance \\\addlinespace[2pt]
8 Sep & Connect WG (as reported in~\cite{selfissued}) & Token Hash Algorithm Implementer's Guide: SHAKE256 for ML-DSA \texttt{at\_\allowbreak{}hash}/\texttt{c\_\allowbreak{}hash} \\\addlinespace[2pt]
27 Aug & Connect WG call~\cite{wgaug} & Consensus to make ignoring unknown \texttt{kty} a MUST in conformance tests (issue \#2147); RS256 fallbacks in several specs noted (issue \#2153) \\
\bottomrule
\end{tabularx}
\end{table}

The OIDF guidance~\cite{oidfblog} makes five points. TLS should migrate first, because PQ key exchange protects current traffic. Larger keys and signatures may break software with fixed size limits. Libraries must skip unknown JWKs instead of rejecting the whole set. RPs should move individually through \texttt{id\_\allowbreak{}token\_\allowbreak{}signed\_\allowbreak{}response\_\allowbreak{}alg}. Classical keys should rotate faster until they are retired. It also lists JOSE library support as of October 2026, and the Python libraries PyJWT and Authlib had no ML-DSA plans at that time.

At the 17 December call, the group did not agree on whether to recommend hybrids or pure PQ. One participant proposed recommending hybrids containing at least one PQ algorithm without naming specific ones; another warned that recommending pure PQ could be dangerous for deployments that must use hybrids~\cite{wgdec}. Two participants called algorithm agility the most important goal, and one suggested treating the guidance as a living implementer's guide~\cite{wgdec}.

OSKAN addresses a concrete failure. Some deployed JWK Set parsers reject the whole set when it contains one unknown key. Its FAQ reports testing 28 OIDC libraries. With an ML-DSA key in the set, current releases kept verifying RS256 tokens, with two conditional exceptions: one library when built with Go 1.26, and one that fails if the key carries no alg. When unknown GREASE-style entries were added as well, six of the 28 rejected the whole set~\cite{oskan}. Outside those 28, current releases of some JOSE helpers, including Google's Java token verifier and node-jose, reject the whole set over a single ML-DSA key~\cite{oskan}. OSKAN therefore publishes new keys in a separate \texttt{keys\_\allowbreak{}uri}, lists its algorithms in order of preference in a new \texttt{id\_\allowbreak{}token\_\allowbreak{}signing\_\allowbreak{}alg\_\allowbreak{}values\_\allowbreak{}sorted} metadata value, and lets each client request an algorithm at the token endpoint~\cite{oskan}. These names are from the 17 December text and are still listed as open issues. A draft of 24 December takes the opposite route and keeps \texttt{jwks\_\allowbreak{}uri}: a client whose whole pipeline skips unusable keys sends \texttt{Accept: application/\allowbreak{}jwks+json}, and the OP may withhold PQ keys from other clients~\cite{campbell}. The FAQ also notes that an ML-DSA-65 signature alone exceeds the 4,096-byte cookie size that it says browsers must support~\cite{oskan} (RFC 6265 states this as a recommendation, not a requirement~\cite{rfc6265}). Section~\ref{sec:4} measures this directly.

\subsection{Where the discussion stands, and what we measure}\label{sec:2.3}

Our reading of the discussion as of 29 December 2026 is that the direction of the migration is largely settled, the choice of signatures and mechanisms is not, and the performance cost has not been quantified.

\begin{itemize}
  \item \textbf{Largely settled:} TLS key agreement migrates first~\cite{oidfblog}, and libraries must ignore keys they do not recognise instead of rejecting the whole JWK Set~\cite{oidfblog,wgaug}. Two participants also named algorithm agility as the most important goal~\cite{wgdec}.
  \item \textbf{Undecided:} whether to recommend hybrid or pure PQ signatures, and whether to name composites~\cite{wgdec}; how clients and OPs negotiate algorithms and publish new keys~\cite{oskan,demedeiros,campbell}; and how quickly a withdrawn algorithm stops being accepted~\cite{arora}. Which ML-DSA parameter set suits which token or certificate has not been discussed explicitly in the OIDF, although NIST now recommends ML-DSA-65 by default~\cite{nisttrans}.
  \item \textbf{Not quantified:} the published tests cover library behaviour~\cite{oskan,arora}. The arguments about cost, such as larger tokens and certificate chains, come without measurements of time or of complete messages.
\end{itemize}

The third point is the gap this paper addresses. We organise it into five questions, which the experiments and configurations in Section~\ref{sec:3} answer (Table~\ref{tab:plan}).

\begin{table}[!htb]
\centering\small
\caption{Open performance questions in the discussion, and the experiments that answer them. Experiments E1--E3 and configurations A--F are defined in Section~\ref{sec:3}; A$'$ is the ES256 baseline with classical TLS.}\label{tab:plan}
\begin{tabularx}{\linewidth}{@{}>{\raggedright\arraybackslash}X>{\raggedright\arraybackslash}p{0.25\linewidth}>{\raggedright\arraybackslash}p{0.2\linewidth}>{\raggedright\arraybackslash}p{0.12\linewidth}@{}}
\toprule
Question & State of the discussion & Experiment and comparison & Results \\
\midrule
Q1. What does migrating TLS key agreement first cost? & Recommended, cost not stated~\cite{oidfblog} & E2; E3: A$'$ vs B & \ref{sec:4.2}, \ref{sec:4.3} \\\addlinespace[2pt]
Q2. What do ML-DSA token signatures cost the OP and the RPs, and how much does the parameter set matter? & Parameter set not discussed explicitly & E1; E3: B vs C, E vs F & \ref{sec:4.1}, \ref{sec:4.3} \\\addlinespace[2pt]
Q3. Do composite signatures cost noticeably more than pure ML-DSA? & No decision between hybrid and pure PQ~\cite{wgdec} & E1; E3: C vs D & \ref{sec:4.1}, \ref{sec:4.3} \\\addlinespace[2pt]
Q4. What do PQ certificates add to a login? & Raised on 17 December~\cite{wgdec} & E2 and the WAN model; E3: C vs E & \ref{sec:4.2}--\ref{sec:4.4} \\\addlinespace[2pt]
Q5. Which size limits do PQ tokens and certificate chains reach? & Risk noted, no figures for complete messages~\cite{oidfblog,oskan} & Message sizes in E1--E3 & \ref{sec:4.1}--\ref{sec:4.4} \\
\bottomrule
\end{tabularx}
\end{table}

Algorithm negotiation, JWK Set robustness and withdrawal are questions of interoperability rather than speed, so we do not test them. Sections~\ref{sec:5.5} and~\ref{sec:6} relate our size measurements to them.

\section{Methodology}\label{sec:3}

\subsection{Environment}\label{sec:3.1}

We ran all experiments on five machines on 21 December 2026 (the Azure VM on 23 December). After the first version of this paper appeared, an independent contributor ran the same harness on two more: an Ice Lake server VM (E1--E3, 28 December) and an x86 laptop (E1, 29 December). We recomputed every figure we quote from their raw files. Table~\ref{tab:env} in Section~\ref{sec:4.5} lists all seven. The reference environment, reported in detail in Sections~\ref{sec:4.1}--\ref{sec:4.4}, is a container on a cloud virtual machine with 2 vCPUs (Intel Xeon at 2.3~GHz) and 7.8~GB of memory. All traffic used the loopback interface. We report medians across repetitions and focus on differences between configurations.

Every machine ran the same toolchain, installed by a setup script that verifies checksums: uv 0.14.0, Python 3.13.18, OpenSSL 3.6.5 built from source with \texttt{-\allowbreak{}O3}, and pyca/cryptography 50.0.1 built from source and statically linked to that OpenSSL. We build cryptography from source because the prebuilt wheels bundle platform-specific OpenSSL builds. The macOS arm64 wheel bundles an OpenSSL 4.0.2 compiled without optimization flags, which made ML-DSA-44 signing 9.5 times slower on the same Apple M2 (3,084~\textmu{}s against 323~\textmu{}s with our build). That comparison changes both the version and the build flags, but the version does not explain it: on the reference Xeon, the prebuilt wheel with the same OpenSSL 4.0.2 signs in 465~\textmu{}s, close to the 455~\textmu{}s of our 3.6.5 build. Each run records the OpenSSL version and compiler flags actually used. The C compiler is the one component we do not pin; it comes from the operating system, and Table~\ref{tab:env} gives its version. Table~\ref{tab:exp} summarizes the three experiments.

\begin{table}[!htb]
\centering\small
\caption{Experiments.}\label{tab:exp}
\begin{tabularx}{\linewidth}{@{}>{\raggedright\arraybackslash}p{0.2\linewidth}>{\raggedright\arraybackslash}p{0.3\linewidth}>{\raggedright\arraybackslash}X@{}}
\toprule
Experiment & Software & Procedure \\
\midrule
E1. JWS primitives & Python 3.13.18, cryptography 50.0.1 (OpenSSL 3.6.5) & Compact JWS implementation over the library primitives; median of 7 timed batches \\\addlinespace[2pt]
E2. TLS 1.3 handshake & OpenSSL 3.6.5, C harness & 1,500 full handshakes over memory BIOs, repeated 3 times; client and server CPU timed separately; bytes counted per direction \\\addlinespace[2pt]
E3. OIDC end to end & Python, pyOpenSSL 26.5.1 (OpenSSL 3.6.5) & OP, RP and RS as separate processes; 500 logins per run, 3 runs per configuration; per-process CPU time reported by each process \\
\bottomrule
\end{tabularx}
\end{table}

The ID Token payload contains 15 typical claims in E1 and 14 in E3 (\texttt{iss}, \texttt{sub}, \texttt{aud}, \texttt{nonce}, \texttt{acr}, \texttt{amr}, \texttt{at\_\allowbreak{}hash}, \texttt{sid}, profile claims). Certificate chains have three levels (root, intermediate, leaf). The server sends the intermediate and the leaf. Session resumption and tickets are disabled, so every handshake is a full handshake.

We implemented composite signatures following the LAMPS and JOSE construction: \texttt{M' = Prefix \textbar{}\textbar{} Label \textbar{}\textbar{} len(ctx) \textbar{}\textbar{} ctx \textbar{}\textbar{} PH(M)}. ML-DSA signs \texttt{M'} with the label as context, ECDSA or EdDSA signs \texttt{M'}, and the two signatures are concatenated~\cite{josecomposite,rfc10073}. We did not check our implementation against the drafts' test vectors.

ML-DSA signing time varies because of rejection sampling. Mean, minimum and maximum are therefore misleading summaries~\cite{riou}, so we report medians: of batch means in E1 and E2, and of individual logins in E3. Each E3 run starts with 20 warm-up logins that are not counted, and the configurations run in the same fixed order in each of the three rounds, so slow drift within a round can bias the comparison between neighbouring configurations.

E1 and E2 measure elapsed time around single-threaded, in-memory operations. We call this CPU time below, but on a shared machine it can include scheduling delays. E3 reports login latency as elapsed time at the client; the per-process CPU times in E3 come from the operating system. We say ``CPU'' for E1, E2 and the per-process times, and ``latency'' for logins.

Background load and power conditions can distort even the ratios. The laptop was first measured while in ordinary use: ML-DSA-44 signing came out at 30.2 times ES256, with a standard deviation of 13\% across batches. The same laptop with the same toolchain, idle and on mains power, gave 20.6 times and 6\%. That change is larger than the spread between machines. We use the second run and keep the first in the repository as a record. We suggest that PQ benchmarks report the spread across batches next to each ratio.

\subsection{End-to-end flow}\label{sec:3.2}

Each login performs the following steps:

\begin{enumerate}
  \item Browser $\rightarrow$ OP: \texttt{GET /\allowbreak{}authorize}, 302 redirect with an authorization code.
  \item Browser $\rightarrow$ RP: \texttt{GET /\allowbreak{}callback?code=\ldots{}}.
  \item RP $\rightarrow$ OP: \texttt{POST /\allowbreak{}token} with a \texttt{private\_\allowbreak{}key\_\allowbreak{}jwt} client assertion. The OP verifies the assertion and signs an ID Token and a JWT access token.
  \item The RP verifies the ID Token.
  \item RP $\rightarrow$ RS: \texttt{GET /\allowbreak{}api} with the access token as a Bearer token. The RS verifies it.
\end{enumerate}

This gives three JWS signatures and three verifications per login. It requires four TLS handshakes when every connection is new (``cold''), or two when the RP pools its back-channel connections to the OP and RS (``pooled''). The RP fetches the OP's JWK Set once at start-up and caches it.

\subsection{Configurations}\label{sec:3.3}

\begin{table}[!htb]
\centering\small
\caption{Configurations of the end-to-end experiment.}\label{tab:cfg}
\begin{tabularx}{\linewidth}{@{}l>{\raggedright\arraybackslash}Xll@{}}
\toprule
ID & Token signature & TLS certificate & TLS key agreement \\
\midrule
A & RS256 & ECDSA P-256 & X25519 \\
A$'$ (baseline) & ES256 & ECDSA P-256 & X25519 \\
B & ES256 & ECDSA P-256 & X25519MLKEM768 \\
C & ML-DSA-44 & ECDSA P-256 & X25519MLKEM768 \\
D & ML-DSA-44-ES256 (composite) & ECDSA P-256 & X25519MLKEM768 \\
E & ML-DSA-44 & ML-DSA-44 & X25519MLKEM768 \\
F & ML-DSA-65 & ML-DSA-65 & X25519MLKEM768 \\
\bottomrule
\end{tabularx}
\end{table}

Table~\ref{tab:cfg} lists the seven configurations. B corresponds to the OIDF's ``TLS first'' recommendation~\cite{oidfblog}. C and D migrate token signatures while keeping WebPKI-style certificates. E and F migrate both layers.

\section{Results}\label{sec:4}

\subsection{JWS signatures and token sizes}\label{sec:4.1}

\begin{figure}[!htb]
\centering
\includegraphics[width=\linewidth]{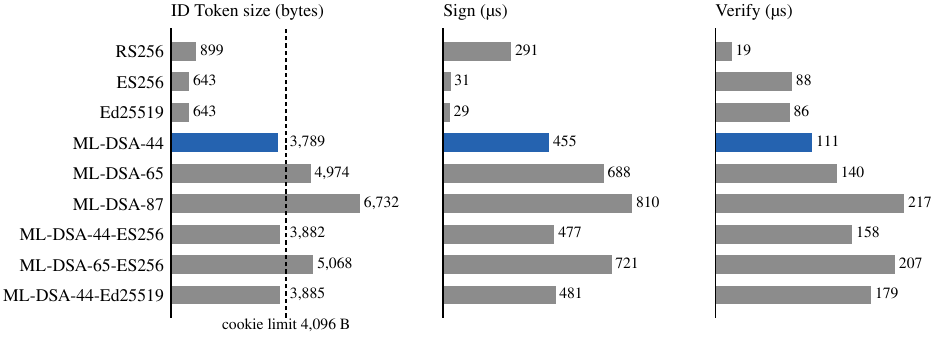}
\caption{JWS primitives in the reference environment (E1): ID~Token size, signing time and verification time. Sign and verify times are raw primitive costs over a signing input of about 600~bytes, as medians of 7~batches. Relative to ES256, ML-DSA-44 makes the token 5.9~times larger and signing about 15~times slower, but verification only 1.26~times slower.}\label{fig:1}
\end{figure}

Sections~\ref{sec:4.1}--\ref{sec:4.4} report the reference environment (Xeon, 2 vCPU) in detail; Section~\ref{sec:4.5} compares all environments. With ML-DSA-44 the ID Token becomes 5.9 times larger and signing about 15 times slower than ES256, while verification is only 1.26 times slower (Figure~\ref{fig:1}).

The added computation falls mostly on whoever signs. In our flow the OP signs two tokens per login and the RP signs one client assertion. Changing only the token signature (B to C) splits the added CPU time about 61--63\% to the OP, 33--36\% to the RP and 2--5\% to the RS, on all six machines of Section~\ref{sec:4.5}. An RP that authenticates with a client secret signs nothing and only verifies. Migration from RS256 is a special case: RS256 verifies fast and signs slowly, so RPs moving from RS256 to ML-DSA-44 see verification grow about sixfold (19~\textmu{}s to 111~\textmu{}s). Key generation goes the other way: about 0.1~ms for ML-DSA-44 against about 42~ms for RSA-2048, which makes frequent rotation cheap.

\subsection{TLS 1.3 handshakes}\label{sec:4.2}

\begin{figure}[!htb]
\centering
\includegraphics[width=\linewidth]{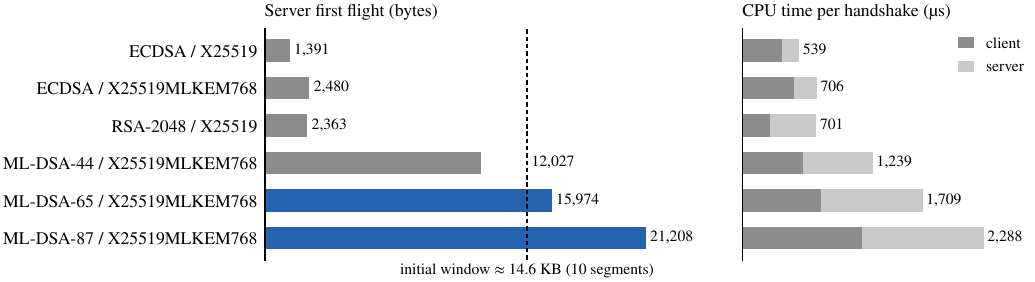}
\caption{TLS~1.3 full handshakes in the reference environment (E2). The server sends the intermediate and leaf certificates. ML-DSA-65 and larger chains exceed the TCP initial window. Medians of $3\times1{,}500$ handshakes with OpenSSL~3.6.5; hybrid key agreement grows the client flight from 309 to 1,487~bytes.}\label{fig:2}
\end{figure}

Hybrid key agreement adds about 2.3~KB and 167~\textmu{}s of CPU (+31\%) per handshake. With that hybrid group fixed, ML-DSA certificates multiply the server's first flight by 4.8 to 8.6 and handshake CPU by 1.8 to 3.2 (Figure~\ref{fig:2}). Against today's ECDSA and X25519 handshake, the two changes together give 9 to 15 times the first flight and 2.3 to 4.2 times the CPU.

With ECDSA certificates fixed, total handshake CPU was 539~\textmu{}s with X25519, 706~\textmu{}s with X25519MLKEM768, 738~\textmu{}s with SecP256r1MLKEM768 and 539~\textmu{}s with pure ML-KEM-768. ML-KEM-768 alone therefore costs about the same as X25519, and a hybrid adds roughly the cost of its classical share plus the extra bytes. Certificates are about 430~B with ECDSA, 4.0~KB with ML-DSA-44 and 5.6~KB with ML-DSA-65; each carries one public key and one signature, so chain size grows linearly with chain length.

\subsection{End-to-end Authorization Code flow}\label{sec:4.3}

\begin{figure}[!htb]
\centering
\includegraphics[width=\linewidth]{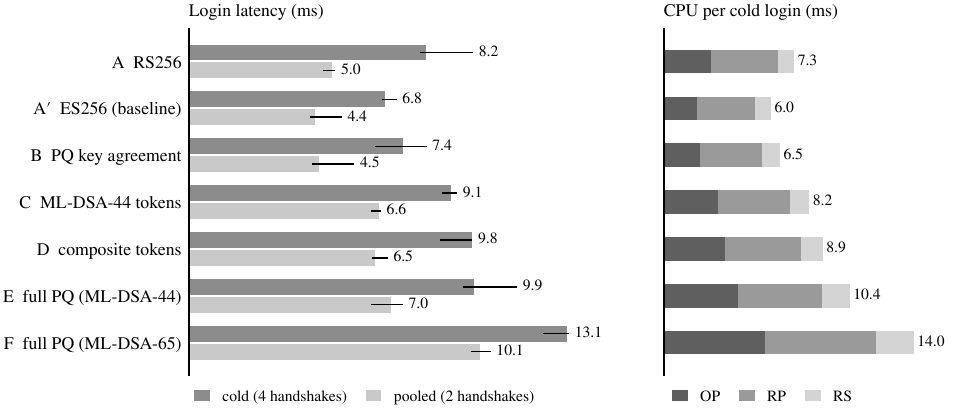}
\caption{End-to-end login in the reference environment (E3), on loopback without network delay. Medians of 3~runs of 500~logins; whiskers show the range across runs. Full PQ with ML-DSA-44 (E) raises cold login latency from 6.8 to 9.9~ms.}\label{fig:3}
\end{figure}

Full PQ at ML-DSA-44 (configuration E) adds 3.1~ms (+46\%) to a cold login; ML-DSA-65 (F) adds 6.3~ms (+93\%) (Figure~\ref{fig:3}). F differs from E in both the tokens and the certificates.

Pooling the back channel shortens logins by 23--40\%. Because handshakes then make up less of what remains, the relative cost of PQ signatures rises (E: +61\% pooled). Most of the extra CPU comes from the three ML-DSA signatures per login, two at the OP and one at the RP, and from handshakes with ML-DSA certificates. Table~\ref{tab:size} gives the message sizes. The ID Token row uses the E1 payload; the ID Tokens returned in the flow were slightly smaller (587, 3,734 and 4,919 bytes).

\begin{table}[!htb]
\centering\small
\caption{Message sizes by token signature algorithm.}\label{tab:size}
\begin{tabularx}{\linewidth}{@{}Xrrr@{}}
\toprule
Message & ES256 & ML-DSA-44 & ML-DSA-65 \\
\midrule
ID Token (benchmark payload) & 643~B & 3,789~B & 4,974~B \\
JWT access token & 362~B & 3,509~B & 4,694~B \\
Token response & 1,028~B & 7,322~B & 9,692~B \\
Token request with \texttt{private\_\allowbreak{}key\_\allowbreak{}jwt} & 499~B & 3,646~B & 4,831~B \\
JWK Set (one key) & 160~B & 1,824~B & 2,677~B \\
\bottomrule
\end{tabularx}
\end{table}

\subsection{WAN latency model}\label{sec:4.4}

In our model of wide-area links, the extra round trip from ML-DSA-65 and ML-DSA-87 certificate chains dominates every other cost. We did not measure TCP behaviour. We modelled the two browser-facing connections of a login (to the OP and the RP). Each connection costs one TCP round trip, one TLS round trip, one more round trip if the server's first flight exceeds a 10-segment initial window (14,600 bytes~\cite{rfc6928}), serialization of the measured bytes, and the measured CPU time. HTTP request round trips are common to all configurations and excluded. Table~\ref{tab:wan} shows the result.

\begin{table}[!htb]
\centering\small
\caption{Modelled handshake time per login. The first row is the total; the other rows are differences from it.}\label{tab:wan}
\begin{tabularx}{\linewidth}{@{}>{\raggedright\arraybackslash}X>{\raggedleft\arraybackslash}p{0.1\linewidth}>{\raggedleft\arraybackslash}p{0.155\linewidth}>{\raggedleft\arraybackslash}p{0.155\linewidth}>{\raggedleft\arraybackslash}p{0.165\linewidth}@{}}
\toprule
Certificate / key agreement & Server first flight & Domestic fixed (RTT 20~ms, 100 Mbit/s) & Mobile (RTT 60~ms, 10 Mbit/s) & Intercontinental (RTT 150~ms, 50 Mbit/s) \\
\midrule
ECDSA / X25519 (baseline) & 1.4~KB & 81.4~ms & 243.8~ms & 601.6~ms \\
ECDSA / X25519MLKEM768 & 2.5~KB & +0.7~ms & +4.0~ms & +1.1~ms \\
ML-DSA-44 / X25519MLKEM768 & 12.0~KB & +3.3~ms & +20.3~ms & +5.2~ms \\
ML-DSA-65 / X25519MLKEM768 & 16.0~KB & +44.9~ms & +147.6~ms & +307.4~ms \\
ML-DSA-87 / X25519MLKEM768 & 21.2~KB & +46.9~ms & +157.1~ms & +310.2~ms \\
\bottomrule
\end{tabularx}
\end{table}

The baseline row gives the total handshake time per login; the other rows give the difference from it. Of the +147.6~ms on the mobile link, 120~ms are the extra round trips on the two connections and most of the rest is transfer time at 10~Mbit/s. The model is deliberately simple and ignores loss, pacing and QUIC.

\subsection{Reproducibility across environments}\label{sec:4.5}

\begin{figure}[!htb]
\centering
\includegraphics[width=\linewidth]{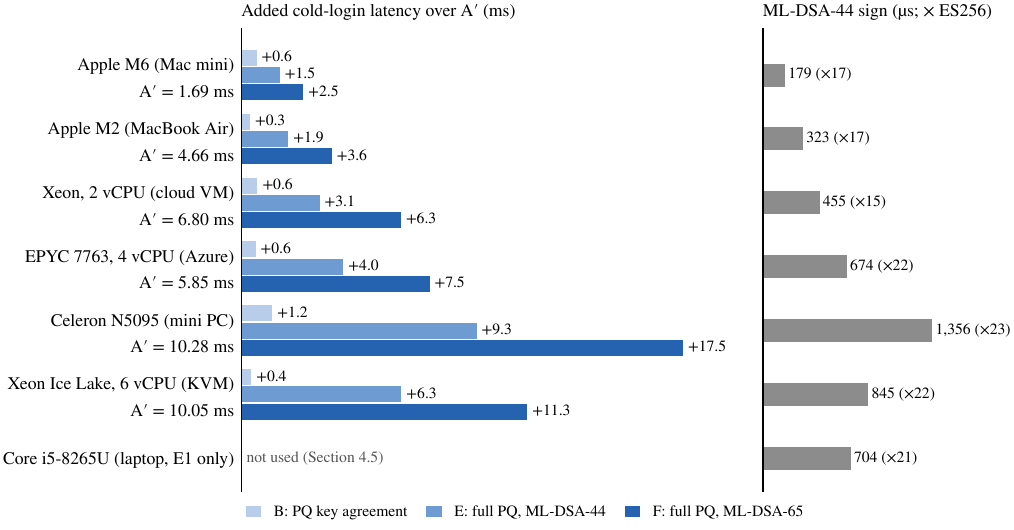}
\caption{Added login latency on six machines and ML-DSA-44 signing time on seven, all with the same pinned library versions. Full PQ with ML-DSA-44 (E) adds 1.5--9.3~ms (+40--91\%) to a cold login. Left: medians of 3~runs of 500~logins on loopback. Right: medians of 7~batches (E1).}\label{fig:4}
\end{figure}

The qualitative login results hold on all six machines that ran E3, and the token results on all seven; the absolute cost of a signature varies by up to 7.6 times between machines. The machines differ in CPU, operating system, virtualization, core count and compiler, so we do not attribute the differences to the CPU alone. E1--E3 ran on three virtual machines, one x86 mini PC and two Apple Silicon Macs, and E1 also on a laptop, with the same pinned software (Figure~\ref{fig:4}, Table~\ref{tab:env}).

\begin{table}[!htb]
\centering\small
\caption{Environments and machine-dependent metrics. The run-to-run range is the largest (max $-$ min) / median of the cold login latency across the seven configurations. The last two machines were measured by M.~Agnihotri.}\label{tab:env}
\begin{tabularx}{\linewidth}{@{}>{\raggedright\arraybackslash}p{0.17\linewidth}>{\raggedright\arraybackslash}X>{\raggedright\arraybackslash}p{0.095\linewidth}>{\raggedright\arraybackslash}p{0.13\linewidth}>{\raggedright\arraybackslash}p{0.13\linewidth}>{\raggedright\arraybackslash}p{0.085\linewidth}@{}}
\toprule
Environment & CPU, arch & Virtual\-ization & Hybrid key agreement, extra CPU per handshake & ML-DSA-44 \textdiv{} ES256 (sign / verify) & Max run-to-run range in E3 \\
\midrule
Apple M6, Mac mini & Apple M6, arm64, 12 cores; Clang 21 & none (macOS) & +43~\textmu{}s (+19\%) & 16.8\texttimes{} / 1.26\texttimes{} & 2\% \\\addlinespace[2pt]
Apple M2, MacBook Air & Apple M2, arm64, 8 cores; Clang 21 & none (macOS) & +72~\textmu{}s (+17\%) & 16.6\texttimes{} / 1.25\texttimes{} & 6\% \\\addlinespace[2pt]
Xeon, cloud VM (reference) & Intel Xeon 2.3~GHz, x86\_64, 2 vCPU; GCC 13.3 & cloud VM (container) & +167~\textmu{}s (+31\%) & 14.6\texttimes{} / 1.26\texttimes{} & 24\% \\\addlinespace[2pt]
EPYC, Azure VM (D4as\_v5) & AMD EPYC 7763, x86\_64, 4 vCPU; GCC 13.3 & Hyper-V & +154~\textmu{}s (+21\%) & 22.3\texttimes{} / 1.71\texttimes{} & 3\% \\\addlinespace[2pt]
Celeron mini PC (Green G2) & Intel Celeron N5095, x86\_64, 4 cores; GCC 15.2 & none (Linux) & +267~\textmu{}s (+20\%) & 23.1\texttimes{} / 1.74\texttimes{} & 4\% \\\addlinespace[2pt]
Xeon, oVirt VM (contributed) & Intel Xeon Ice Lake, x86\_64, 6 vCPU; GCC 16.2 & KVM & +204~\textmu{}s (+22\%) & 21.5\texttimes{} / 1.72\texttimes{} & 8\% \\\addlinespace[2pt]
Laptop (contributed) & Intel Core i5-8265U, x86\_64, 8 threads; GCC 15.2 & WSL2 & not used & 20.6\texttimes{} / 1.96\texttimes{} & not used \\
\bottomrule
\end{tabularx}
\end{table}

The laptop contributes E1 only. Its earlier full run varied by up to 66\% between rounds on cold logins, so we use neither its login latencies nor its handshake times. The Ice Lake VM presents its vCPUs as six single-core sockets, and the contributor observed no CPU steal during the run. Token, signature and JWK Set sizes were identical on all seven machines for every algorithm.

Four observations follow.

\begin{itemize}
  \item \textbf{Ordering is stable.} On all six machines the cold-login configurations rank B $<$ C $<$ D $<$ E $<$ F, and hybrid key agreement costs 17--31\% of handshake CPU (43--267~\textmu{}s). That is the order of the medians. The ranges over the three runs overlap for some neighbours: A$'$ and B, C and D, and D and E on the reference Xeon; D and E on the M2; A$'$ and B on the Ice Lake VM.
  \item \textbf{Percentages depend on the harness.} The M6 has the smallest added latency for full PQ (+1.5~ms) and the Celeron the largest (+9.3~ms), yet both come to about +90\%. Across machines the percentage varies less (40--91\%) than the added time (1.5--9.3~ms). The percentage, however, also depends on how much non-cryptographic work the harness does, so it does not transfer to other software. We report both.
  \item \textbf{The ML-DSA-to-ES256 ratio varies less than the cost itself.} Signing time for ML-DSA-44 spans a factor of 7.6 across the seven machines, but its ratio to ES256 only a factor of 1.6. Two Apple machines and the reference Xeon give 15--17\texttimes{}; the other four x86 machines give 21--23\texttimes{}.
  \item \textbf{Noise depends on the environment.} The Xeon container varied by 24\% between runs, so its absolute values should be read as indicative. The Azure VM varied by 3\%, the Ice Lake VM by 8\% and the physical machines by 2--6\%.
\end{itemize}

The reference Xeon is the outlier among the x86 machines. Its ES256 signing time is ordinary (31~\textmu{}s, against 30--39~\textmu{}s on the EPYC, the Ice Lake VM and the laptop), but its ML-DSA-44 signing is the fastest (455~\textmu{}s, against 674--845~\textmu{}s). We looked for a cause in the software and found none. ML-DSA in OpenSSL 3.6.5 is C code that calls SHAKE through the library's Keccak implementation. The source tree contains AVX2 and AVX-512VL versions of Keccak, but the x86\_64 build compiles only the scalar assembly, so no x86 machine in our set could take a vector path for the hash. In a separate test on another Xeon we built the same source with GCC 13.3, GCC 14.2 and Clang 18.1. Median ML-DSA-44 signing times were 542, 552 and 485~\textmu{}s (15 rounds), a spread of 14\%, and masking AVX-512 changed the GCC 13.3 result by 7\%, inside the scatter between rounds. Neither effect approaches the factor of 1.5--1.9. A difference in CPU generation or effective clock is possible, but our data cannot test it. The hypervisor hides the exact model, and for the runs in this paper the harness did not record clock frequency, cache size or the time-stamp counter rate. A frequency reported inside a guest is not reliable evidence either, since it can be nominal. On Arm, OpenSSL 3.6.5 uses the SHA-3 instructions for Keccak on Apple M1 to M4 but not on the M6, which it does not recognise; the M2 and the M6 nevertheless have the same ratio.

Comparing neighbouring configurations separates the steps of the migration. Across the six machines, ML-DSA-44 token signatures (B to C) add 0.6--4.5~ms to a cold login, and composite instead of pure ML-DSA-44 tokens (C to D) add 0.2--1.4~ms. ML-DSA-44 certificates (C to E) add 0.4--3.6~ms, and moving both tokens and certificates to ML-DSA-65 (E to F) adds 0.9--8.2~ms.

The composite step is larger than its cryptography explains on some machines (Table~\ref{tab:comp}). In E1, a composite signature costs about the sum of its parts: across the seven machines and three composites, signing took between 5.5\% less and 10.7\% more than the two components, mostly within the scatter between batches. A login has three signatures and three verifications, so configuration D should add three ES256 signatures and three verifications to C. This prediction is close on the two Macs and the EPYC. On the other three machines the measured step is 1.4--2.7 times the prediction. On the Ice Lake VM the CPU time reported by the three server processes grew by the same amount as the latency in every round, to within 0.08~ms, so the excess is computation rather than waiting. We have not found its source. On these three machines the measured step may therefore overstate what composite signatures themselves cost. On all three, however, the prediction lies within the range over the three rounds, so variation between rounds may explain part of the difference.

\begin{table}[!htb]
\centering\small
\caption{Added cold-login latency of composite over pure ML-DSA-44 tokens (C to D). The prediction is three times the E1 cost of an ES256 JWS signature plus verification. It uses the measured time of the whole JWS operation, not the raw primitive times of Figure~\ref{fig:1}. The measured step is the difference between the medians of D and C; the last column instead pairs C and D within each of the three rounds.}\label{tab:comp}
\begin{tabularx}{\linewidth}{@{}Xrrr@{}}
\toprule
Environment & Predicted (ms) & Measured (ms) & Range over rounds (ms) \\
\midrule
Apple M6 & 0.14 & 0.16 & 0.16 to 0.16 \\
Apple M2 & 0.25 & 0.24 & 0.24 to 0.51 \\
Xeon (reference) & 0.32 & 0.72 & $-$0.09 to 0.72 \\
EPYC & 0.40 & 0.37 & 0.33 to 0.46 \\
Celeron & 0.79 & 1.13 & 0.78 to 1.28 \\
Xeon Ice Lake & 0.52 & 1.42 & 0.41 to 1.58 \\
\bottomrule
\end{tabularx}
\end{table}

One anomaly remains in the key agreement step. On the M6, configuration B adds 0.60~ms per login, while four handshakes at +43~\textmu{}s predict about 0.17~ms; on the other four machines we ran the two agree within about 0.2~ms. (On the Ice Lake VM the measured step was smaller than predicted, 0.39 against 0.82~ms, but its baseline varied by 0.77~ms between rounds.) On the M6 the CPU time reported by the OP, RP and RS rose by only 0.15~ms, so most of the difference lies outside the server processes. We have not identified the cause.

The choice of baseline changes the picture. RS256 is still the common starting point: 9 of the 11 public OPs surveyed in the OSKAN FAQ publish only RSA keys~\cite{oskan}. Against configuration A (RS256), full PQ at ML-DSA-44 adds 0.4--5.0~ms (+8--34\%). ML-DSA-44 signing takes 0.62--1.01 times as long as RS256 on five machines, 1.24 times on the laptop and 1.56 times on the reference Xeon, while verification takes 4.1--6.1 times as long. For an OP that signs with RS256 today, the move costs mainly bytes and RP verification time, not signing capacity.

\section{Discussion: Implications for the OIDF Migration}\label{sec:5}

\subsection{Size, not computation, is the binding constraint}\label{sec:5.1}

In our end-to-end runs the full PQ configuration at ML-DSA-44 added 1.5--9.3~ms per cold login depending on the machine, which is small next to a wide-area round trip of 20--150~ms. The constraints that can break deployments are size limits. An ML-DSA-44 ID Token (3,789 bytes in our payload) leaves about 300 bytes before the 4,096 bytes per cookie that RFC 6265 asks browsers to support, a recommended minimum that counts the name, value and attributes together~\cite{rfc6265}. An ML-DSA-65 ID Token (4,974 bytes) exceeds it outright. In practice the ML-DSA-44 margin is mostly theoretical. RPs that keep the token in a cookie usually encrypt it first, and Base64 encoding of the ciphertext alone brings 3,789 bytes to about 5,050 (calculated, not measured). Exceeding the limit does not always break a login: common libraries split a large session over several cookies~\cite{oauth2proxy,chunking}. The growth then shows up in the total size of the request headers, which servers and proxies also limit. RPs that hold tokens on the server and send the browser only a session identifier are not affected. This confirms with measured tokens the concern raised in the OSKAN FAQ~\cite{oskan} and the OIDF guidance~\cite{oidfblog}.

The Authorization Code flow keeps tokens on the back channel, which shields the front channel from most of this growth. Features that carry signed objects through the browser are more exposed: \texttt{id\_\allowbreak{}token\_\allowbreak{}hint} on RP-Initiated Logout, \texttt{form\_\allowbreak{}post} and fragment response modes, request objects without PAR, and DPoP proofs. JWT access tokens grow to 3.5--4.7~KB and travel in \texttt{Authorization} headers, where reverse proxies apply per-header limits.

\subsection{TLS: key agreement is cheap, certificates are not}\label{sec:5.2}

Hybrid key agreement (configuration B) adds about 2.3~KB and 43--267~\textmu{}s of CPU per handshake, 17--31\% of the handshake cost on all six machines. That is measurable but small: at most 1.2~ms per login with four handshakes. An earlier run on the reference machine showed no difference (679~\textmu{}s against 682~\textmu{}s), which we attribute to noise in that run. The data supports the OIDF's ``TLS first'' recommendation~\cite{oidfblog}: there is no performance reason to delay it.

PQ certificates behave differently. An ML-DSA-44 chain (leaf plus intermediate) makes the server's first flight 12.0~KB, inside a 10-segment initial window of about 14.6~KB with roughly 2.6~KB to spare. ML-DSA-65 (16.0~KB) and ML-DSA-87 (21.2~KB) chains cross it, which in our model costs one extra round trip per new connection. That margin holds only for our minimal chain, which carries no SCTs or stapled OCSP response. Two SCTs signed with ML-DSA-44 would add about 4.9~KB and push it over; one would just fit, and so would two SCTs signed with ECDSA as today, at about 120~bytes each. A second intermediate certificate (about 4.0~KB) would exceed the window even without SCTs. Because ML-DSA keys and signatures are high-entropy, certificate compression cannot recover much of this. An independent estimate for public Web handshakes, which typically carry two SCT signatures, puts ML-DSA at 14.7--18.6~KB, above the window even in the smallest case~\cite{ristic}. Another study confirms that latency rises in steps once a chain exceeds the flight limit~\cite{chou}. QUIC is tighter still: before address validation a server may send at most three times the bytes it has received~\cite{rfc9000}, which is 3.6~KB after a minimum-size 1,200-byte client datagram and 4.5~KB after a 1,500-byte one. Our results support the remark at the 17 December call that TLS 1.3 alone is not enough and that implementers will separately need to move to Merkle Tree Certificates~\cite{wgdec}.

\subsection{Signing capacity at the OP and the RP}\label{sec:5.3}

Verification cost rises little (1.25--1.96 times ES256 for ML-DSA-44), so resource servers, and RPs that only verify, barely notice the change. Signing becomes 15--23 times slower than ES256 with OpenSSL 3.6.5, though it takes only 0.62--1.56 times as long as RS256. ML-DSA-44 signing took 179--1,356~\textmu{}s across our machines, a 7.6-fold spread: one core produces about 740 signatures per second on the Celeron N5095 and about 5,600 on the Apple M6. With two signatures per login, token signing alone caps an OP core at roughly 370 to 2,800 logins per second, so CPU selection matters for OP capacity planning. AVX2 implementations of Round 3 Dilithium, from which ML-DSA derives, sign about four times faster than portable C~\cite{zheng}, so the library also matters, as does HSM and KMS support for ML-DSA.

An RP that uses \texttt{private\_\allowbreak{}key\_\allowbreak{}jwt} signs once per login, half as often as the OP, and took about a third of the added CPU time in our runs. This matters little to a single application, but a gateway that performs logins for many applications should be sized for it as well.

\subsection{Hybrid and composite signatures}\label{sec:5.4}

The Connect WG has not decided whether to recommend hybrids~\cite{wgdec}. Our data shows the performance cost is not a reason to avoid them. Composite ML-DSA-44-ES256 adds 93 bytes to the ID Token (96 for ML-DSA-44-Ed25519 and 94 for ML-DSA-65-ES256, each against its pure ML-DSA counterpart) and about 46~\textmu{}s to verification compared with plain ML-DSA-44 in the reference environment, and 0.2--1.4~ms to a login across six machines. The decision can therefore rest on security policy and regulation. There is a tension, however. The JOSE composite draft defines fixed pairs such as \texttt{ML-\allowbreak{}DSA-\allowbreak{}44-\allowbreak{}ES256}~\cite{josecomposite}, while WG participants argued against naming specific hybrids because their classical components may break and should be swappable~\cite{wgdec}. NIST's schedule makes this concrete: under it, P-256 stops being usable alone after 2027 but may remain as one half of a dual signature whose other half is approved~\cite{nisttrans}. The classical half then no longer adds approved protection of its own.

\subsection{Negotiation, JWK Sets and caching}\label{sec:5.5}

An ML-DSA-44 public key adds about 1.8~KB to a JWK Set, against 160 bytes for P-256. During migration an OP may publish classical, PQ and possibly composite keys, each with a successor for rotation, giving JWK Sets of 5--10~KB. Size is a secondary issue here. The primary one is parser robustness: one unrecognised \texttt{AKP} key can make a fragile library reject the whole set~\cite{oidfblog,oskan}. RFC 7517 only says implementations SHOULD ignore unknown key types~\cite{rfc7517}; the OpenID Signature Keys draft goes further and forbids a verifier from failing because an unselected key has an unknown kty or alg~\cite{sigkeys}. Four kinds of mitigation are on the table: conformance tests that enforce ignoring unknown \texttt{kty} values~\cite{wgaug}, an individual draft that would turn the SHOULD in RFC 7517 into a MUST~\cite{sharma}, OSKAN's separate \texttt{keys\_\allowbreak{}uri}~\cite{oskan}, and content negotiation on the existing \texttt{jwks\_\allowbreak{}uri}~\cite{campbell}. The last needs no new metadata, but it requires caches to keep the two responses apart (\texttt{Vary: Accept}). Critics on the lists add that a lost header would silently return a client to classical keys, and that broken clients get no signal to fix themselves~\cite{madden}. For size, the two approaches are alike: if the OP withholds PQ keys from other clients, they reach only the clients that ask for them.

Withdrawing one key and retiring a whole algorithm are different operations. If the OP signals the change only through its JWK Set and metadata, either takes effect only when cached copies expire. An RP can stop accepting an algorithm at once through its own configuration, for example its registered \texttt{id\_\allowbreak{}token\_\allowbreak{}signed\_\allowbreak{}response\_\allowbreak{}alg}. Comments on OSKAN proposed requiring verifiers to honour explicit freshness and cap cache lifetimes, for example at 24 hours~\cite{arora}. A follow-up on 18 December tested six JWT libraries with default settings. None read the Cache-Control header; five stopped accepting a withdrawn key within 10 minutes, and one still accepted it after 24 hours~\cite{arora}. Our RP fetched the JWK Set once and never refreshed it, which is less strict than most of those libraries. A cache bound turns the JWK Set fetch into a recurring cost, which matters more as the set grows.

\subsection{Beyond OpenID Connect Core}\label{sec:5.6}

The same size and signing costs carry over to other OIDF specifications, though we did not measure them.

\begin{itemize}
  \item \textbf{FAPI 2.0:} \texttt{private\_\allowbreak{}key\_\allowbreak{}jwt}, signed request objects and DPoP proofs each add a client-side ML-DSA signature to the requests that carry them; with DPoP that includes every API call. On a low-power CPU such as the Celeron N5095 each ML-DSA-44 signature costs about 1.4~ms, so constrained clients will feel this more than servers do.
  \item \textbf{OpenID Federation:} A trust chain is a sequence of signed entity statements, each embedding a JWK Set. A back-of-envelope estimate with ML-DSA-44 gives about 6~KB per statement and about 18~KB for a three-statement chain, against about 2.4~KB with ES256 (one key and 300 bytes of other claims per statement). Trust anchors with long-lived keys may also prefer ML-DSA-65 or -87, which increases this further.
  \item \textbf{OpenID for Verifiable Credentials:} Issuer signatures and key-binding JWTs signed on wallets move signing to mobile devices and secure elements, where PQ support and performance are least mature.
\end{itemize}

\section{Open Issues and Future Work}\label{sec:6}

The items in Table~\ref{tab:issues} are open in the OIDF discussion as of 29 December 2026~\cite{wgdec,arora}, or follow from our measurements or from the schedule NIST published on 30 December~\cite{nisttrans}. For each we note what evidence would help settle it. One methodological point applies to all of them: PQ performance claims should state the library build used, since prebuilt packages can differ by an order of magnitude across platforms (Section~\ref{sec:3.1}).

\begin{table}[!tbp]
\centering\small
\caption{Open issues in the OIDF discussion, or raised by our measurements, and the evidence that would help to settle them.}\label{tab:issues}
\begin{tabularx}{\linewidth}{@{}>{\raggedright\arraybackslash}p{0.27\linewidth}>{\raggedright\arraybackslash}p{0.3\linewidth}>{\raggedright\arraybackslash}X@{}}
\toprule
Issue & Status & Evidence that would help \\
\midrule
Algorithm negotiation: OSKAN~\cite{oskan}, per-request parameter~\cite{demedeiros}, or existing client metadata~\cite{oidfblog} & OSKAN presented on 17 Dec; discussion deferred~\cite{wgdec} & Interoperability tests across the deployed libraries; cost of serving and caching a second key document \\\addlinespace[2pt]
JWK Set robustness: ignoring unknown \texttt{kty} becomes a MUST & Conformance team consensus, Aug 2026~\cite{wgaug}; an individual draft~\cite{sharma} flagged for review on 17 Dec~\cite{wgdec}; content negotiation proposed as an interim step on 24 Dec~\cite{campbell} & Census of library behaviour beyond the 28 libraries reported in~\cite{oskan} \\\addlinespace[2pt]
Hybrid vs pure PQ, and whether to name composites & No decision~\cite{wgdec} & Our data: composite adds 93~B and at most 1.4~ms per login over ML-DSA-44, so the choice can rest on policy \\\addlinespace[2pt]
Which ML-DSA level for which artefact & Not discussed explicitly in the OIDF; NIST recommends ML-DSA-65 by default~\cite{nisttrans}, CRYPTREC ML-DSA-65 or -87 where possible~\cite{cryptrec} & Our data: ML-DSA-65 tokens exceed the size of one cookie, as do encrypted ML-DSA-44 tokens; ML-DSA-65/87 chains add an RTT in our model. Guidance is needed on whether short-lived tokens may use ML-DSA-44 \\\addlinespace[2pt]
Withdrawal bounded by cache lifetimes & Proposed on the list, with measurements of six libraries~\cite{arora}; pull request planned if OSKAN is adopted & The same tests for Go and Java libraries; fetch load at large OPs under a cache bound \\\addlinespace[2pt]
RS256 fallbacks written into existing specifications & Identified, Aug 2026~\cite{wgaug} & Spec-by-spec inventory and errata \\\addlinespace[2pt]
Inventory of size limits in intermediaries & Size risk noted in~\cite{oidfblog}; limits not collected & Measured limits for common proxies, CDNs, WAFs and API gateways \\\addlinespace[2pt]
PQ certificates and Merkle Tree Certificates for OP and RP endpoints & Raised on 17 Dec~\cite{wgdec} & WAN measurements with real chains and Merkle Tree Certificates \\\addlinespace[2pt]
Annual algorithm review and rotation & Proposed on 17 Dec, with PCI DSS 12.3.3 as a model~\cite{wgdec} & Operational experience from early adopters \\\addlinespace[2pt]
Deprecation of ES256 and other weakened JOSE algorithms & Individual draft at IETF~\cite{jonesalg}; NIST disallows new P-256 signatures after 2027~\cite{nisttrans} & Inventory of profiles and RPs that accept only ES256; guidance on moving directly to ML-DSA or through ES384 \\\addlinespace[2pt]
\texttt{at\_\allowbreak{}hash} and \texttt{c\_\allowbreak{}hash} for ML-DSA & SHAKE256 specified in the Token Hash Algorithm Implementer's Guide~\cite{selfissued}; SLH-DSA pending & Library support tests \\\addlinespace[2pt]
ML-DSA in HSMs and cloud KMS & Not discussed & Signing throughput and latency on hardware \\
\bottomrule
\end{tabularx}
\end{table}

For our own future work we plan to: (1) run the same flows on production OP software; (2) measure WAN latency with emulated delay and loss, and over QUIC; (3) compare optimised ML-DSA implementations and hardware key stores; (4) extend the benchmark to FAPI 2.0, OpenID Federation trust-chain resolution and OpenID for Verifiable Presentations; (5) add Arm server instances and bare-metal x86 servers of known model to the environment set; and (6) find the source of the extra cost in the composite step.

\section{Limitations}\label{sec:7}

\begin{itemize}
  \item \textbf{Environments.} Seven machines cannot represent all deployments; in particular we did not measure large server instances, Arm servers such as Graviton, or hardware security modules. Two of the seven were run by a contributor on machines we have no access to, and one of those covers E1 only. The Xeon container varied by 24\% between runs, so its absolute values are indicative only. An earlier Azure run on a burstable size with the same CPU model (Standard\_B4as\_v2) varied by 19\%; we replaced it and keep its data in the repository.
  \item \textbf{Recorded machine data.} The environment files of our runs hold the CPU model string, selected CPU flags and the toolchain, but not clock frequency, cache sizes or the time-stamp counter rate. Differences between machines can therefore be described but not explained. We have since added these fields to the harness.
  \item \textbf{Order of configurations.} The configurations ran in a fixed order in every round. Randomising the order would separate their differences better from drift.
  \item \textbf{Implementation overhead.} The end-to-end harness is written in Python, so fixed HTTP-handling costs dilute the cryptographic share and drive the percentage figures. Production OPs written in compiled languages are likely to show larger relative increases but similar absolute ones.
  \item \textbf{No real network.} All traffic used loopback. The WAN results in Section~\ref{sec:4.4} come from a model driven by measured bytes, which ignores loss, pacing, QUIC and TLS record framing beyond what we counted.
  \item \textbf{Single ML-DSA implementation.} We measured only OpenSSL's implementation, whose ML-DSA arithmetic is C code without vector instructions, not optimised libraries or hardware. The C compiler differed between machines; in our test its effect was about 14\%.
  \item \textbf{Performance only.} We do not assess the security of any algorithm or parameter set, and we did not measure ES384, the interim choice for deployments that must leave P-256 before they can adopt ML-DSA.
  \item \textbf{Composite implementation.} Our composite signatures follow the draft construction but were not checked against its test vectors. In E1 their performance is close to the sum of the two components, which is what one would expect.
  \item \textbf{Token hash.} E3 computed \texttt{at\_\allowbreak{}hash} with SHA-256 for every algorithm, rather than SHAKE256 for ML-DSA as the Token Hash Algorithm Implementer's Guide specifies~\cite{selfissued}. The cost difference is negligible next to signing.
  \item \textbf{JWK Set retrieval.} The RP fetched the JWK Set once and cached it, so E3 does not include periodic re-fetching.
  \item \textbf{Unexplained results.} On the Apple M6, hybrid key agreement added more login latency than its CPU cost predicts. On three x86 machines, composite tokens added more latency than their components predict; on one of them we could show that the excess is CPU time. The reference Xeon signs with ML-DSA faster than the other x86 machines (all in Section~\ref{sec:4.5}).
\end{itemize}

\section{Conclusion}\label{sec:8}

Migrating OpenID Connect to post-quantum cryptography is affordable in computation and expensive in bytes, and the login results hold on all six machines on which we measured them. A full PQ configuration at ML-DSA-44 adds 1.5--9.3~ms to a login on new connections over ES256, and 0.4--5.0~ms over RS256. Our answers to the five questions of Section~\ref{sec:2.3} are:

\begin{itemize}
  \item \textbf{Q1. TLS key agreement first:} Hybrid key agreement costs 17--31\% of handshake CPU and about 2.3~KB per handshake, and adds 0.3--1.2~ms to login latency. We see no performance reason to delay it.
  \item \textbf{Q2. ML-DSA token signatures:} The OP carries most of the cost (61--63\% of the added CPU time) and an RP that signs client assertions about a third. ML-DSA-44 signing takes 15--23 times as long as ES256 but only 0.62--1.56 times as long as RS256, and its absolute cost varies 7.6-fold between machines. Verification takes 1.25--1.96 times as long as ES256. Full PQ at ML-DSA-65, which also changes the certificates, adds 1.6--2.0 times as much login latency as at ML-DSA-44.
  \item \textbf{Q3. Composite signatures:} ML-DSA-44-ES256 adds 93 bytes per token and 0.2--1.4~ms per login over pure ML-DSA-44, part of which the signatures themselves do not explain. That is small enough for the choice between hybrid and pure PQ to rest on security policy.
  \item \textbf{Q4. PQ certificates:} ML-DSA-44 certificates add 0.4--3.6~ms of processing per login. On wide-area links the round trip matters more: in our model, chains at ML-DSA-65 and above cost one extra round trip per new connection, about 150~ms per login on a mobile link.
  \item \textbf{Q5. Size limits:} A bare ML-DSA-44 ID Token stays about 300 bytes under the 4,096-byte cookie size, but not once it is encrypted for storage; an ML-DSA-65 token exceeds it either way. RPs that keep tokens on the server are not affected. Our ML-DSA-44 certificate chain fits the TCP initial window with about 2.6~KB to spare. Two SCTs signed with ML-DSA-44 would exceed it; two signed with ECDSA would not. We did not calculate stapled OCSP responses.
\end{itemize}

These answers support migrating TLS key agreement first. Token signatures should no longer be left for much later: under NIST's schedule, ES256 may not be used for new signatures after 2027 in the systems it covers~\cite{nisttrans}, and changing the algorithm requires every RP that accepts only ES256 to be updated first.

Our data favours ML-DSA-44 for short-lived tokens on size alone, while NIST recommends ML-DSA-65 by default and allows ML-DSA-44. We measured cost, not security, so we do not recommend one over the other. A deployment that chooses ML-DSA-65 should keep tokens out of cookies and expect, by our model, an extra round trip where it also uses ML-DSA-65 certificates.

Performance does not decide the choice between hybrid and pure signatures. We did not measure algorithm negotiation or withdrawal, and the cost of a second key document and of frequent re-fetching at a large OP remains open (Table~\ref{tab:issues}). These points depend mainly on policy and interoperability, so agility and conformance tests that make JWK Set parsing robust deserve the effort.

\section*{Acknowledgements}

We thank Mayur Agnihotri (Head of Threat Research, StraightArc Technologies Pvt Ltd; ORCID \href{https://orcid.org/0009-0007-0137-3780}{0009-0007-0137-3780}) for running the benchmark on the Ice Lake VM and the laptop, for releasing the raw data, and for a discussion that improved our analysis of measurement noise, of the composite step and of the differences between machines.

This work was supported in part by access to OpenAI models provided through the ChatGPT for Academic Researchers program. The second author used this access to have the published first version of this paper reviewed. OpenAI had no role in the study design, the measurements, the analysis or the decision to publish.

\section*{Use of Generative AI}

The authors used Claude (Anthropic), a generative AI system, to develop the benchmark harness, run the measurements in the reference environment, analyse the results, survey the cited sources, and draft and translate the text. For this version, the second author had Codex (OpenAI, model gpt-6.3-astra), accessed through the ChatGPT for Academic Researchers program, review the published first version; its findings were checked with Claude against the paper, the cited RFCs and the released data before we acted on them. The authors are responsible for the entire content of this paper.

\appendix
\section{Artifact Description}

The benchmark harness, raw results for all seven machines and a comparison tool are released under the MIT License at \url{https://github.com/fujie/oidc-pqc-bench}; the raw results are in its \texttt{data/\allowbreak{}} directory. A single command, \texttt{./\allowbreak{}run.\allowbreak{}sh}, installs the pinned toolchain (verifying every download by SHA-256), runs E1--E3, and writes an archive with the raw data, an environment record and a summary. \texttt{tools/\allowbreak{}compare.\allowbreak{}py} merges archives from several machines into an HTML report and a CSV file. The compiler and AVX-512 test of Section~\ref{sec:4.5} is in \texttt{tools/\allowbreak{}openssl\_\allowbreak{}variants.\allowbreak{}py} and \texttt{data/\allowbreak{}openssl-variants/}. Table~\ref{tab:art} lists the contents.

\begin{table}[!htb]
\centering\small
\caption{Contents of the artifact.}\label{tab:art}
\begin{tabularx}{\linewidth}{@{}>{\raggedright\arraybackslash}p{0.27\linewidth}>{\raggedright\arraybackslash}X@{}}
\toprule
Component & Files \\
\midrule
Pinned toolchain & \texttt{setup.\allowbreak{}sh}, \texttt{versions.\allowbreak{}env} (uv, Python, OpenSSL, Rust, cryptography source checksums), \texttt{requirements.\allowbreak{}lock} (hash-locked packages), \texttt{build-\allowbreak{}constraints.\allowbreak{}txt} \\\addlinespace[2pt]
Runner and Docker image & \texttt{run.\allowbreak{}sh}, \texttt{Dockerfile} \\\addlinespace[2pt]
JWS primitives (E1) & \texttt{jose\_\allowbreak{}pq.\allowbreak{}py}, \texttt{bench\_\allowbreak{}jws.\allowbreak{}py} \\\addlinespace[2pt]
TLS handshake (E2) & \texttt{tls/\allowbreak{}mkcerts.\allowbreak{}sh}, \texttt{tls/\allowbreak{}hs.\allowbreak{}c} \\\addlinespace[2pt]
End-to-end flow (E3) & \texttt{e2e/\allowbreak{}minihttps.\allowbreak{}py}, \texttt{e2e/\allowbreak{}oidc\_\allowbreak{}e2e.\allowbreak{}py} \\\addlinespace[2pt]
Analysis & \texttt{tools/\allowbreak{}envinfo.\allowbreak{}py}, \texttt{tools/\allowbreak{}summarize.\allowbreak{}py}, \texttt{tools/\allowbreak{}compare.\allowbreak{}py}, \texttt{data/\allowbreak{}} \\
\bottomrule
\end{tabularx}
\end{table}

Supported platforms are glibc-based Linux on x86\_64 and aarch64, and macOS on Apple Silicon and Intel; other systems can use the Docker image. Each run's \texttt{env.\allowbreak{}json} records the CPU, virtualization, compiler, the OpenSSL version and compiler flags seen by the Python stack, and whether all pinned versions matched.

\end{document}